UNIVERSITÄT BONN

CENTER FOR SCIENCE & THOUGHT

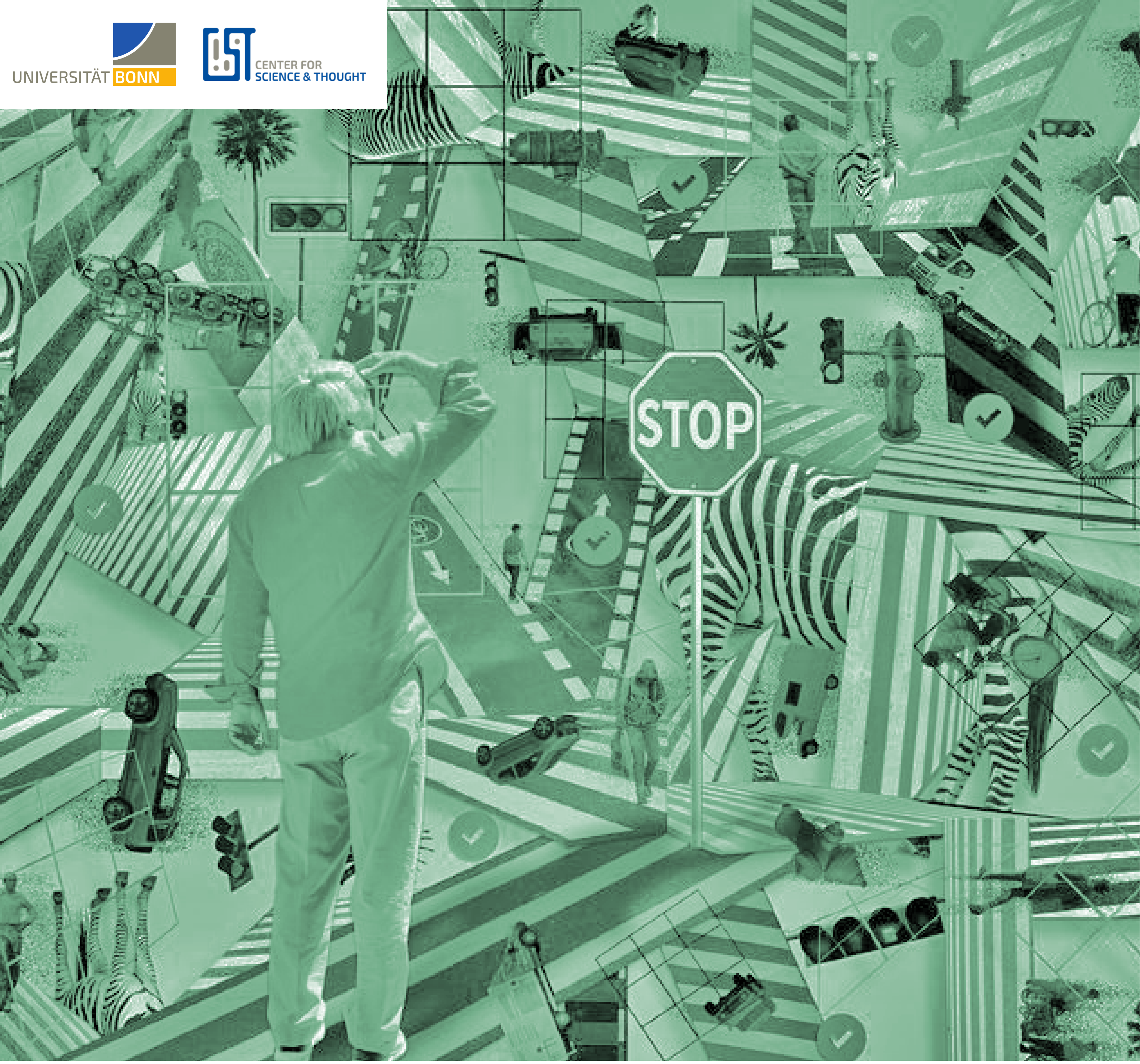

# Catalog of Field-specific Ethical Requirements for AI Certification

Nicholas Kluge Corrêa
Julia Maria Mönig

ZERTIFIZIERTE KI
Qualität sichern. Fortschritt gestalten.

POWERED BY
KI NRW

Gefördert durch:
Ministerium für Wirtschaft,
Industrie, Klimaschutz und Energie
des Landes Nordrhein-Westfalen

# Catalog of Field-Specific Ethical Requirements for AI Certification

September 2025

**Nicholas Kluge Corrêa**
Center for Science and Thought
University of Bonn
kluge@uni-bonn.de

**Julia Maria Mönig**
Center for Science and Thought
University of Bonn
moenig@uni-bonn.de

## Summary

How to deal with ethical challenges when using artificial intelligence (AI) applications in the fields of arts, biometric profiling, industry and critical infrastructure, law enforcement, medicine and care and social networks? The "Catalog of Field-specific ethical requirements" offers guidance and provides a basis for ethical reflection on this question.

This work continues our effort tied to the "Zertifizierte KI" project, one of the KI.NRW flagship projects, financed by the Ministry of Economic Affairs, Innovation, Digitalization, and Energy of the State of North Rhine-Westphalia. The project seeks to develop certification methods for trustworthy artificial intelligence (AI). While in our *Use Case Catalog* we documented 18 potential fields of application for AI systems, in our Catalog of General Ethical Requirements for AI Certification, we sought to propose general principles, evaluation criteria, normative recommendations, and practical implementations that can help developers and other types of stakeholders in making trustworthy AI development a pragmatic endeavor. Building upon the above mentioned works, this study explores the ethical challenges of applying the general principles and practices we mapped onto specific fields of application.

## Contents

# 1 Background & Motivation

Certification is a formal process through which an individual, organization, or product is assessed and verified against established standards to ensure competence, quality, and best practices. Due to the high stakes involved, certification is a common practice in fields where reliability is paramount, such as healthcare [109], aviation [28], information security [34], and many others [45, 65, 121]. These sectors often deal with critical outcomes where errors or failures can cause significant harm, financial loss, or breach of trust. In essence, certification provides a systematic way to ensure that professionals and products meet stringent requirements, thereby minimizing risks and instilling confidence in stakeholders, including customers, regulators, and the general public.

In the case of systems endowed with artificial intelligence (AI), certification is likely to be applied similarly, particularly in scenarios where, under the European Union (EU) AI Act, they are categorized as high-risk. And given that AI systems are increasingly being deployed in scenarios worthy of ethical consideration, such as healthcare [1] and education [44], the idea of certifying and reviewing these systems becomes overdue. However, methods for promoting this process at scale are still new and experimental. Most of these current proposals for self- or third-party certification require more empirical results regarding their effectiveness [75, 24, 84, 27]. Only a few have been tested or implemented to aid trustworthy development of real-world AI applications [46, 47, 99].

In a broad sense, the AI Act seeks to introduce a product safety framework constructed around its 4 risk categories (i.e. minimal, limited, high, and unacceptable). Approaching the idea of a general EU framework for AI certification, it, for example, imposes requirements for market entrance and certification of high-risk AI Systems through a mandatory CE-marking procedure while also drawing heavily on the model of certification of *"safe"* products used for many non-AI products in the New Legislative Framework (NLF) for the development of its framework [69].[1]

Given that the AI Act seeks to approach the certification of AI applications and services like the CE marking process for products, we can use it as a starting point for developing future frameworks and methodologies of certification and standardization. Generally, CE marking signifies that a product has been assessed by the manufacturer or an authorized representative to meet EU safety, health, and environmental protection standards. Manufacturers can often self-conduct the CE marking depending on the product's risk level, such as minimal-risk products. However, higher-risk products require *"type approval"* and production conformity assessments by a Notified Body.[2] These procedures involve several modules, such as internal production control, type examination, quality assurance, and product verification. After ensuring the relevant modules are applied, the manufacturer affixes the CE mark and draws up a declaration of conformity detailing the product, applied directives, chosen modules, and the involved Notified Body. This systematic approach ensures products meet necessary safety and compliance standards before market entry [12].

Like CE marking, the AI Act also foresees a governance model where minimal and limited-risk applications can be self-certified. At the same time, stricter concerns, requirements, and certification procedures are left for high-risk applications (e.g., automated welfare benefit systems) and general-purpose systems that present systemic risks.[3] However, given the newness of the AI Act and the fast pace in which the AI industry innovates, much of the *"requirements and certification procedures"*, as well as the definition of what (and how) Notified Bodies will perform audits when required, remain a work in progress project led by many types of organizations across the stakeholder landscape.

Again, most of the AI Act's considerations and provisions revolve around regulating high-risk and general-purpose applications. And, for the sake of this work, these are some considerations that are worth keeping in mind:

- Articles 16 and 43 of the Act compel providers of high-risk AI systems to complete a previous conformance evaluation before placing them on the market. By the NLF model, suppliers must guarantee that their systems meet particular *"essential requirements"* for data governance, technical documentation, record keeping, transparency/information distribution to users, human oversight, robustness, correctness, and security. After proving that these requirements have been met, their system receives the CE certification, allowing it to be distributed in the EU.[4]

[1] This document was finalized in September 2025 and predates the EU Digital Omnibus on AI (Regulation (EU) 2026/1744), presented within the EU “Digital Omnibus” package by the European Commission on 19 November 2025, which entered into force on 27 July 2026 with the aim of simplifying AI Act compliance, extending deadlines for high-risk systems, and introducing targeted new prohibitions.

[2] In the European Union, a Notified Body is an organization designated by a member state to assess whether certain products meet essential technical requirements before they are placed on the EU market. You can find lists for all Notified Bodies, per country, here.

[3] In "A gentle and practical overview of the EU AI Act", we present a summary of the EU AI Act, which covers topics like AI categorization and requirements for high-risk and general-purpose systems, among other details related to the Act.

- Regarding this pre-EU market entry assessment, organizations must demonstrate conformity via a conformity assessment, i.e., self-assessment or self-certification (Article 43). At the same time, specific systems can be downgraded from high-risk to limited risk after proving, via a fundamental rights impact assessment for high-risk AI systems, that such a system poses lower risks to EU citizens’ safety and fundamental rights (Article 27). However, the Act specifies that any human profiling system, like biometric identification or real-time surveillance, cannot be downgraded from high-risk to limited-risk.

- When an AI product is already on the European market, organizations deploying high-risk systems (or general-purpose systems with systemic risks) must monitor the system throughout its lifetime (Article 61), report issues to providers, distributors, and market surveillance authorities (Articles 29 and 62), and deliver information (e.g., datasets or source code) upon requirement of the market surveillance authorities (Article 64).

In summary, the AI Act envisions a governance framework where organizations will primarily be responsible for assessing and self-monitoring their trustworthy development, with some predefined areas of sensitive ethical consideration. As the level of risk increases, notified bodies are required to intervene and audit the system in question. However, it is essential to note that the Act does not strictly specify what criteria should be used or what standards should be followed. Moreover, the Act anticipates that technical committees will create the technical standards to guide this certification process (Article 40), because the Act has to be malleable to the advances of a field that progresses at a fast pace.[5] *And here is where our work joins this front.*

While in our Use Cases Catalog we document 18 different fields of application for AI systems,[6] in the Catalog of General Ethical Requirements for AI Certification, we sought to propose general principles, evaluation criteria, normative recommendations, and practical implementations that can aid developers and other types of stakeholders in making trustworthy AI development a pragmatic endeavor.

In short, given that much of the current EU mode of governance relies on how well organizations can approach the challenges related to trustworthy development, our past works sought to create guidance for stakeholders who need to monitor, document, and improve their systems and creations in the sense of AI trustworthiness.[7]

In this work, we revisit some of the fields of application identified our original Use Cases Catalog and, through our Catalog of General Ethical Requirements for AI Certification, propose how specific general ethical requirements should be regarded in the context of different fields of application. Ultimately, this can help us better understand stakeholders’ main challenges in AI certification (self-administered or not) and trustworthy development.

# 2 Fields of Application

For an AI system to be considered compliant under the EU AI Act, it must satisfy the legal, technical, and risk-management requirements applicable to its intended use and risk category, thereby aligning with the ethical principles and societal values embedded in the Act.

The ethical requirements applicable to AI systems are not uniform across all contexts. Instead, they often shift depending on the field of application, understood here as the domain or sector in which an AI system is designed, deployed, and used. Each field comes with its own operational constraints, societal expectations, regulatory frameworks, and stakeholder dynamics, all of which can influence how requirements are interpreted and implemented. For example, while "data governance" may be a standard requirement across fields, the concrete practices ensuring it in healthcare

[4] Meanwhile, minimal-risk systems do not require fulfilling these requirements. Limited-risk systems can perform procedures in a self-assessment fashion that guarantees minimal transparency and technical documentation without the direct involvement of a notified body.

[5] A strictly defined set of criteria and measures could quickly become obsolete as new paradigms and technologies are invented.

[6] The authors identified the areas using an interdisciplinary approach, together with the project partners from law. Similar classifications of fields can, for instance, be found in the ISO/IEC TR 24030:2024 Information technology — Artificial intelligence (AI) — Use cases [53].

[7] Many of the recommendations made in our general ethical requirements catalog are also presented in the Ethical Problem Solving framework, suggested by Nicholas Kluge Corrêa, which is a methodology to promote the kind of governance the EU Act enforces, either via self-certification or third-party auditing [27]. Similar ideas and implementations are also present in the VCIO (Values-Criteria-Indicators-Observables) framework [47, 99], among other more recent proposals (e.g., HeAt – High-risk EU AI Act Toolkit).

(where sensitive medical records are involved) will differ substantially from those in industrial manufacturing, where proprietary sensor data may be at stake.

A central element in this variability is the presence of ethical tensions, which we define as situations where two or more desirable ethical principles come into conflict, requiring trade-offs or prioritization. These tensions may arise between principles themselves, such as transparency and robustness, where revealing system details to promote openness could expose vulnerabilities, or between principles and other operational needs, such as accuracy versus privacy in biometric identification. In practice, ethical tensions are rarely resolved through simple rules. They require deliberation, negotiation, and often context-specific compromises.

In our *Use Cases Catalog*, we analyzed AI applications across 18 distinct fields of application: Arts, Civil Protection, E-Commerce, Education, Finance, Human Resources, Industry, Justice, Leisure, Medicine & Care, Migration, Asylum & Border Control Management, Military, Mobility, News, Politics, Public Administration, Research, and Social Media. This mapping helped us understand the breadth of operational settings where AI can be deployed, along with their corresponding risk profiles and potential ethical tensions. Building on this analysis, we developed the Catalog of General Ethical Requirements for AI Certification, i.e., a set of actionable recommendations aimed at supporting trustworthy AI development across fields. These recommendations are formulated to be field-agnostic: they can, in principle, be applied to any domain. However, their concrete implementation, as well as the way inherent ethical tensions are addressed, inevitably depends on the specificities of each field. This is why context-aware deliberation becomes crucial. While the general requirements offer a conceptual and practical baseline, their application in a high-stakes field (e.g., law enforcement) will differ from their application in domains where the stakes are less dire. Without such contextualization, there is a risk that the requirements remain too abstract to be meaningfully operationalized. Or worse, that they are applied in ways that undermine the very principles they aim to protect.

In the following sections, we revisit a subset of fields from our original catalog and examine how our general requirements can be adapted to them. We focus on Arts, Biometric Profiling, Industry and Critical Infrastructure, Law Enforcement, Medicine & Care, and Social Media. These fields were chosen for two reasons: (1) they have already been analyzed in our prior work, giving us a solid foundation for discussion; and (2) they receive special attention in the wording and provisions of the EU AI Act, making them particularly relevant to current debates on AI certification. We begin this exploration with the field of *the Arts*. For each field examined thereafter, the reader will find: (1) an introduction to the field itself; (2) a list of incidents involving the use of AI technologies in that domain,[8] (3) a list of actors connected to the accountability chain within the field; (4) a discussion of the tensions and conflicts between different values in that domain; and finally, (5) a set of field-specific ethical requirements for the use of AI in that context. For practical guidance on how to implement and evaluate these requirements, we recommend consulting our Catalog of General Ethical Requirements for AI Certification.

[8] All incidents were retrieved from the AI Incident Database (AIID), which, to date, contains more than 1,300 reports of intelligent systems causing safety, fairness, or other real-world problems.

## 2.1 Arts

Art and technology have long been interconnected, evolving together in a symbiotic relationship that has shaped human culture and creativity [39, 32, 82]. Even though traditionally, artistic creation has been viewed as a domain reserved for human ingenuity, emotions, experiences, and cultural contexts, recent advancements in AI have begun to challenge this paradigm, revealing the potential for machines to augment human creativity. In essence, AI art is digital artwork generated by algorithms developed in the field of artificial intelligence, much like electronic (or digital) art, which uses electronic and digital media as its basis [96]. Most notably known among AI art circles are generative AI systems, which, after being trained on extensive datasets comprising existing artworks, like photographs, poems, drawings, videos, or music,[9] can generate new content that reflects learned patterns and styles [130].

While early efforts, such as Google’s DeepDream, the advent of neural style transfer for images [40], or early attempts of AI-generated stories (e.g., Sunspring),[10] might have been initially perceived as novelties or gimmicks, much like the work of early electronic artists like Golan Levin, Joshua Davis, and Rafael Lozano-Hemmer, some say they are harbingers of a new evolutionary state in human artistic expression, much like early cameras and photography were for painting [78].

From an optimistic view, technology is a powerful augmentative tool, allowing artists to explore new creative possibilities. According to Iannis Xenakis [124], who foresaw the liberating potential of automation in music composition:

> *[...] Freed from tedious calculations, the composer can devote himself to the general problems that the new musical form poses and explore the nooks and crannies of this form while modifying the values of the input data. For example, he may test all instrumental combinations, from soloists to chamber orchestras to large orchestras. With the aid of electronic computers, the composer becomes a sort of pilot: he presses the buttons, introduces coordinates, and supervises the controls of a cosmic vessel sailing in the space of sound across sonic constellations and galaxies that he could formerly glimpse only as a distant dream.*

However, AI art is also tied to several forms of criticism, from Hayao Miyazaki’s stance[11] on AI-generated animations to the 2023 Writers Guild of America strike, aimed at regulating the use of AI to create source material and write, or rewrite, literary material. In general, many members of the creative economy and artistic community take a cautionary stance against the use of AI for creative and artistic purposes due to (1) the devaluation of their craft, (2) the unfair way many content creators feel their art is being used to train systems that eventually could replace them, and (3) the aesthetic stance that (human) art and its appreciation should be an endeavor reserved to humans alone. As a side note, not all AI in art is related to content generation, but also to supporting artistic, academic, and creative work. Uses of AI systems in, for example, advanced object detection [17], iconographic classification [85], genre classification [14], among other use cases, also play a significant role in the processes that support and enable creative and artistic work.

When it comes to regulation, the majority of the concerns raised in the EU AI Act revolve around preoccupations regarding deep fakes. According to it (Article 50 and Recital 134), creators of AI-generated art, mainly when it involves content that resembles real people, objects, places, or events and could be mistaken for authentic or truthful, must disclose that the content has been artificially created or manipulated. This transparency obligation ensures that the audience is aware of the artificial nature of the content. However, when the AI-generated content is part of an evidently artistic, creative, satirical, or fictional work, the obligation is limited to disclosing the existence of such manipulated content in a way that does not hinder the appreciation or enjoyment of the work.

### Incidents & Mishaps

- **Deepfake song causes copyright infringement**: A music track called "Heart On My Sleeve" went viral on social media platforms. The voices and styles of artists Abel Makkonen Tesfaye (The Weeknd) and Aubrey Drake Graham (Drake) were used via style transfer and voice cloning to create the artificial song. The record labels (OVO Sound) responsible for these artists demanded the removal of Heart On My Sleeve due to copyright infringement. According to the record label: *"The training of generative AI using our artists’ music (which represents both a breach of our agreements and a violation of copyright law) as well as the availability of infringing content created with generative AI on digital service providers, begs the question as to which side*

[9] The primary modalities currently used in AI-generated art are text, images/videos, and audio.

[10] Sunspring is a science fiction short filmed released in 2016 that was written by an AI bot using neural networks.

[11] Celebrated Japanese animator and creator of animations like *"Spirited Away"* and *"My Neighbor Totoro"*, Miyazaki has publicly manifested his disapproval of this type of technology as an art media: *"I would never wish to incorporate this technology into my work at all. I strongly feel that this is an insult to life itself".*

*of history all stakeholders in the music ecosystem want to be on: the side of artists, fans and human creative expression, or on the side of deep fakes, fraud and denying artists their due compensation".*

- **AI-Driven Art Theft on Merchandise**: Artists Krista Perry, Larissa Martinez, and Jay Baron have filed a lawsuit against Shein in a California federal court, accusing the company of using AI to replicate their artwork on merchandise without credit or compensation. The artists claim Shein's algorithm identifies trending art online and produces near-identical copies of its products. The lawsuit alleges that Shein's success is driven by high technology rather than original design, with the company's complex corporate structure allowing it to evade accountability for copyright infringement.
- **"Théâtre D'opéra Spatial" wins Art prize**: At the 2022 Colorado State Fair, Jason M. Allen sparked controversy by winning the digital art category with "Théâtre D'opéra Spatial," an artwork created using the AI program Midjourney. Allen openly acknowledged the AI's role in making his piece and defended his entry, insisting he followed the rules. However, the victory ignited a fierce backlash from artists who accused him of cheating and expressed concerns about AI's impact on the future of art.

### Involved Actors and (Potentially) Affected Persons

Below, we present a list of possible actors and affected persons specific to the context of the arts (Table 2.1), to highlight whose interests could be at stake in this area:

| Stakeholder Type | Description |
| --- | --- |
| **Providers of AI systems** | Organizations that develop (and put on the market) AI systems capable of automating or augmenting artistic or creative work |
| **Digital Artisits** | End-users of AI systems developed for artistic and creative applications |
| **Media Platforms** | Platforms for sharing, advertising, or selling of media and art (e.g., Spotify, YouTube, Etsy) |
| **Artists** | Individuals impacted by AI systems, such as artists impersonated by deep fake systems or those whose work is replicated by AI without permission |
| **Source Agents** | Entities or individuals who produce the data used to train AI systems, including works in text, images, video, sound, or other modalities in wich creative work can be expressed |

### Value Conflicts and Tensions

Integrating AI into the artistic domain has introduced significant tensions that we are still learning to alleviate. These arise from innovation, intellectual property, authenticity, economic impact, cultural preservation, and regulatory frameworks.

For starters, AI's ability to generate art by synthesizing existing works presents a groundbreaking expansion of creative potential. However, this innovation is often predicated on using copyrighted material, frequently without the explicit consent of the original creators [42]. This practice raises concerns regarding the balance between fostering innovation and respecting the intellectual property rights of artists. While AI can recombine, transform, and innovate based on a vast corpus of pre-existing art, the absence of clear guidelines or permissions for such use undermines the rights of original creators, as demonstrated by some incidents showcased in previous sections.

Meanwhile, the emergence of AI-generated art also challenges traditional notions of authenticity in the art world. Historically, the value of an artwork has been closely tied to its authenticity, often defined by the human creativity and labor involved in its creation. AI, however, blurs these distinctions by producing works that are sometimes indistinguishable from those created by humans. This raises critical questions about what constitutes *"authentic"* art and whether AI-generated works should be valued on par with those created by humans [54]. The ambiguity surrounding the origin of these works can furthermore develop complications in the art market, where the creator's identity has historically played a crucial role in determining value.

At the same time, automating artistic processes through AI introduces significant economic concerns, particularly regarding the future of human artistic labor and the creative economy [61]. AI’s capacity to mimic human-created art could reduce the demand for human artists, potentially threatening their livelihoods. This raises questions about the devaluation of human labor in the arts and the broader implications for those who rely on their artistic skills for income. Simultaneously, AI tools democratize art-making, enabling non-professionals to engage in innovative practices that were once the domain of trained artists. While this democratization expands access to artistic expression, it may also lead to the perceived devaluation of professional artists’ work and contribute to an oversaturation of low-quality or derivative content.

Given that AI’s ability to mix styles and concepts is practically unrestricted, worries arise regarding cultural misappropriation and misrepresentation. AI in art may inadvertently dilute or misappropriate cultural symbols, traditions, and heritage, as portrayed by one of Google’s Text-to-Image models in 2024. Such incidents show the tensions between embracing innovation, protecting diversity, and respecting cultural/historical traditions and facts. For these reasons and others not cited, the EU AI Act has introduced transparency requirements mandating the disclosure of AI involvement in creating artworks. However, while these regulations aim to protect consumers and ensure informed engagement with art, they also raise concerns about the potential limitation of artistic expression. For some artists, the ambiguity or mystery surrounding the creation of a work is an integral part of its appeal.

### Ethical Requirements

- **Respect for Intellectual Property**: AI systems often rely on extensive datasets that include copyrighted material. Without explicit permission from the original creators, this can lead to unauthorized use and reproduction of their works, raising significant concerns about intellectual property infringements. AI systems used in artistic creation should be designed to comply with copyright laws, including mechanisms for securing necessary licenses for training data. Transparency about the sources of training data should be maintained, and fair use policies should be rigorously adhered to.
- **Transparency in AI-Generated Art**: Blending human and machine-created art can blur the lines between human and AI-made content. This ambiguity can impact the value and authenticity of artworks and potentially mislead audiences about the nature of the art they engage with. Artists, platforms, and creators must disclose when AI has generated or significantly influenced a piece of art.
- **Fair Compensation for Human Artists**: Using AI to replicate or generate art based on the works of human artists without proper compensation can undermine creators’ livelihoods and devalue their contributions. Systems and platforms employing AI for generating art must implement mechanisms to ensure that human artists are fairly compensated for using their works. This includes addressing issues related to royalties, licensing fees, and other forms of remuneration.
- **Mitigation of Cultural Misappropriation**: AI systems that generate art can sometimes inadvertently misappropriate or misrepresent cultural symbols and traditions. This can lead to the dilution or distortion of cultural heritage, which may be harmful or offensive to communities. AI providers and artists should implement safeguards to prevent cultural misappropriation. This includes involving cultural experts in developing and reviewing AI systems and ensuring that cultural symbols and traditions are used respectfully and with proper attribution.

## 2.2 Biometric Profiling

Biometrics refers to identifying individuals based on their unique biological or behavioral characteristics, such as fingerprints, facial features, or voice patterns. These characteristics are typically persistent and challenging to conceal, making them ideal for accurately verifying and identifying individuals [56]. Over the past few decades, the profiling field has evolved, leveraging biometrics to construct detailed profiles of individuals or groups. This practice, known as biometric profiling [8], has become a powerful tool across various domains, including medicine [57], crime prevention [112], and e-commerce [128], by enabling precise characterization and linking of individuals to multiple profiles.

Among the most common and widely recognized forms of biometric identification are fingerprint recognition, facial recognition, and iris scanning. Fingerprint recognition, one of the earliest and most reliable forms of biometrics, capitalizes on the unique patterns of ridges and valleys present on an individual’s fingertips, which remain consistent throughout life [55]. Facial recognition systems, increasingly popular due to advancements in artificial intelligence, analyze the geometry of facial features such as the distance between the eyes, the shape of the chin, and the contour of the face [63]. Iris scanning, which captures the patterns in the colored ring of the eye, offers an exceptionally high level of accuracy due to the complexity and stability of iris patterns over time [106].

In addition to these well-established methods, more obscure and emerging biometric modalities are gaining traction, driven by the need for enhanced security and the integration of biometrics into various applications. One such modality is vein pattern recognition, which uses near-infrared light to capture the unique patterns of veins beneath the skin’s surface, typically in the hand or finger [73]. Another emerging technique we can cite is gait recognition, which identifies individuals based on their walking patterns [91], shape recognition, which uses the unique shape and structure of an individual’s outer ear to identify them [126], and electroencephalogram (EEG) patterns, which analyze brainwave activity to authenticate individuals based on the uniqueness of their neurological responses to specific stimuli [95].

With biometric technologies’ extensive use and widespread application across various domains, particularly in sensitive areas such as national security, law enforcement, and healthcare, several significant concerns have emerged regarding their deployment in high-stakes contexts [119]. One of the primary issues is the potential for privacy violations. Biometrics involves collecting and storing highly personal and immutable biological data, raising concerns about how it is stored, who has access to it, and how it might be used or misused [123]. In essence, the permanence of biometric data — unlike passwords or identification numbers, which can be changed if compromised — poses a unique risk, as the breach of biometric information could have lifelong consequences for individuals.

Another concern relates to the accuracy and reliability of biometric systems, particularly in scenarios where incorrect identification could lead to severe consequences. Though statistically rare, false positives or negatives in biometric identification can have profound implications, such as wrongful arrests or denial of access to critical services [127]. The potential for bias in biometric systems, especially those that rely on machine learning algorithms trained on biased datasets, further exacerbates these concerns. Studies have shown that facial recognition systems, for example, may exhibit higher error rates for individuals of certain ethnicities, raising ethical and legal questions about the fairness and equity of these technologies [118, 114].

Moreover, integrating biometrics into surveillance practices has sparked debates over civil liberties and the potential for state overreach. Facial recognition and gait analysis in public spaces, often without the consent of individuals, have led to concerns about erosion of privacy and the normalization of mass surveillance [68, 83]. Although valuable for enhancing security, these technologies also carry the risk of creating a surveillance society in which individuals are constantly monitored and assessed based on their biometric data. In summary, the ethical implications of biometric profiling, where individuals are categorized and potentially discriminated against based on their biometric characteristics, pose significant challenges. The potential for biometric data to reinforce existing social inequalities, perpetuate discrimination, or diminish our rights to anonymity and privacy is an issue that demands our attention.

Given the array of concerns surrounding biometric technologies, the EU AI Act classifies specific applications of biometrics as high-risk, reflecting the potential for significant harm in high-stakes contexts. Precisely (according to Annex III), the Act designates remote biometric identification systems as high-risk (Recital 54), acknowledging the profound privacy and security implications when these systems are employed at a distance, often without the knowledge or consent of the identified individuals. However, the Act distinguishes by excluding AI systems designed solely for biometric verification, where the primary purpose is to confirm a person’s identity, such as in secure access systems, provided these applications comply with existing Union or national laws. Additionally, the Act categorizes as high-risk any AI systems used for biometric categorization based on sensitive or protected attributes (i.e., race, gender, ethnicity) due to the heightened risk of discrimination and bias. Furthermore, AI systems employed for emotion recognition are also considered high-risk, given the potential for misuse and ethical concerns regarding interpreting and manipulating individuals’ emotional responses.

Mentions and directives on the use of biometric data are documented in several other parts of the EU AI Act concerning their definition (Article 3), limitations (e.g., Recital 95), prohibitions (e.g., Recital 30, Article 5), sensitive use cases (e.g., Recital 32 and 33), and obligations for providers and deployers of such systems (e.g., Recital 35, Article 26).

### Incidents & Mishaps

- **A breach in Apple’s FaceID identification**: Apple’s FaceID facial recognition system, featured in the iPhone X, presented vulnerabilities when used by certain groups. Specifically, identical twins can unlock each other’s phones, and children under 13 face a higher likelihood of false matches due to their underdeveloped facial features. In a security guide, Apple advises against using FaceID for young children and recommends using a passcode instead. Even though biometrics are presented as safer than traditional identification methods, the technology remains susceptible to problems tied to the sensitive and evolving nature of human features over time.
- **Clearview AI’s facial recognition tool controversy**: Clearview AI developed a face-matching algorithm using scraped images from social media platforms like Instagram and Facebook without user consent, amassing over three billion images while violating platform policies and potentially infringing on privacy regulations. This tool, marketed to law enforcement, allows officers to upload a picture and receive links to public photos of the individual. This controversy has sparked calls for stronger federal privacy laws and regulation of biometric data, as current state-level protections, like the California Consumer Privacy Act and Illinois’ Biometric Information Privacy Act, may not be sufficient to address the broader implications of such mass data collection.
- **Korean government’s unauthorized use of biometric data**: The Korean government transferred 170 million facial images of domestic and foreign travelers to private companies for developing AI-based immigration screening systems without obtaining user consent. This data, which includes sensitive biometric information such as face images, nationality, gender, and age, was used to train AI algorithms aimed at advancing immigration processes. Civic groups have expressed concerns, citing unprecedented information rights violations, as facial data was collected and used without proper consent, violating privacy regulations and potentially setting a dangerous precedent for biometric data handling.

### Involved Actors and (Potentially) Affected Persons

Below, we have a list of possible actors and affected persons specific to the context of Biometric Profiling (Table 2.2):

### Value Conflicts and Tensions

The widespread adoption of biometric profiling technologies introduces significant value conflicts driven by the tension between the convenience and enhanced security these systems offer and the ethical concerns they raise. Biometric systems are praised for their potential to streamline authentication processes, providing users with efficient and seamless access to services by leveraging their inherent biological characteristics. This ease of use, where an individual *"is"* their password, eliminates the need to remember PINs or passwords, enhancing security and reducing identity theft. However, these benefits are not without their costs, as the traits that make biometric data appealing (i.e., its permanence and personal nature) also introduce serious risks.

One of the biometrics’ most significant value conflicts is the tension between security and surveillance. In many situations, and especially those tied to law enforcement, biometric technologies are often deployed in public spaces to improve safety and security. Yet, their use frequently collides with civil liberties, including the right to privacy, freedom of movement, and protection from unwarranted state surveillance. The state, tasked with ensuring public safety, increasingly uses biometric profiling to manage large populations, particularly in urban environments. These systems provide authorities with sophisticated tools for identifying individuals and preventing crimes. However, deploying biometric surveillance technologies in public spaces often leads to concerns about the erosion of privacy, as citizens may be subjected to continuous monitoring without their consent or knowledge.

While many individuals are willing to sacrifice some level of privacy in exchange for the convenience and security that biometric systems offer, particularly in controlled environments such as unlocking smartphones or secure access to personal devices, this willingness typically diminishes when third parties, such as governments or corporations, are involved. The safety versus privacy dichotomy becomes significantly pronounced when biometric data is collected without explicit consent, as in the case of law enforcement agencies utilizing facial recognition technologies for

| Stakeholder Type | Description |
| --- | --- |
| **AI Development Companies** | Companies developing AI algorithms for biometric profiling, including facial recognition, fingerprint scanning, and other biometric technologies for security, healthcare, and surveillance. |
| **Government Agencies** | Public institutions using biometric data for law enforcement, border control, and national security, often collecting data from citizens and immigrants. |
| **Private Corporations** | Companies using biometric systems to enhance security, customer identification, or streamline processes in banking, telecommunications, and e-commerce sectors. |
| **Healthcare Institutions** | Hospitals and clinics using biometrics for patient identification, secure access to medical records, and personalized healthcare solutions. |
| **Biometric Device Manufacturers** | Companies designing and producing hardware for biometric systems, including fingerprint scanners, facial recognition cameras, and iris scanners. |
| **Civil Liberties Organizations** | Advocacy groups focused on privacy and human rights, working to ensure that the deployment of biometric systems complies with legal and ethical standards. |
| **End Users (Citizens and Consumers)** | Individuals whose biometric data is collected and processed, often with concerns regarding privacy, data security, and potential misuse of their sensitive information. |

surveillance. In such cases, individuals often express concerns that their biometric data could be used in ways that violate their freedoms, with the potential for abuse by governments or private entities.

A related tension arises from biometric technologies’ potential biases and inaccuracies. While marketed as accurate and reliable, biometric systems are not immune to errors, especially across different demographic groups. Studies have shown that specific biometric modalities, particularly facial recognition, can exhibit significantly higher error rates for individuals of particular ethnicities, genders, or ages. These disparities raise concerns about fairness and discrimination, particularly in high-stakes contexts such as law enforcement and healthcare, where incorrect identification can have profound consequences. The over-reliance on biometric systems in these areas may reinforce existing societal inequalities, as marginalized groups disproportionately bear the brunt of these inaccuracies, further exacerbating tensions surrounding fairness and equity.

Moreover, the permanence of biometric data presents a unique and enduring risk. Unlike passwords or identification numbers that can be altered in case of a breach, biometric data is immutable. It cannot be changed or replaced if compromised. This reality leads to heightened concerns about the long-term consequences of data breaches, particularly when third-party entities store biometric information. Individuals may be more willing to provide biometric data for personal convenience, but remain wary of how it might be stored, shared, or repurposed without their knowledge. The possibility of losing control over such deeply personal information is often seen as too expensive despite biometric technologies’ security and efficiency benefits.

In many cases, even when individuals opt out of biometric-enabled systems, they may still find their data being used to improve or train these systems without their consent. For instance, images collected from public sources or social media platforms are often used to develop facial recognition algorithms. This practice further amplifies the value conflict between individual autonomy and collective security, as ensuring public safety may necessitate collecting and processing personal biometric data, often without explicit approval from those whose data are being utilized.

Ultimately, the tension between biometric profiling’s advantages (i.e., enhanced security, speed, and convenience) and its risks to privacy, fairness, and civil liberties encapsulates the broader societal debate.

### Ethical Requirements

- **Informed Consent and Transparency**: AI biometric profiling systems must obtain explicit, informed consent from individuals before collecting, processing, or storing their biometric data. Users should know how their data will be used, stored, shared, and the potential risks involved. Information should be presented in clear, accessible language to ensure genuine understanding and consent.
- **Data Minimization and Purpose Limitation**: Biometric data collection should be limited to what is strictly necessary for the intended purpose. AI systems must avoid collecting excessive or irrelevant biometric information, adhering to the principle of data minimization. Using biometric data should be limited to the specific purpose for which consent was obtained, preventing scope creep and potential misuse.
- **Bias Mitigation and Fairness**: Developers must proactively address and mitigate potential biases in biometric profiling AI systems. This includes using diverse, representative datasets during training, regularly auditing the system for discriminatory outcomes, and implementing strategies to correct identified biases to ensure equitable treatment across different demographic groups.
- **Accuracy and Reliability Standards**: Biometric profiling systems must meet high standards of accuracy and reliability, particularly in high-stakes contexts where errors could have serious consequences. Systems should be rigorously tested across diverse populations[12] to minimize false positives and negatives, with mechanisms for ongoing performance monitoring and error correction.
- **Right to Opt-Out and Alternatives**: Individuals should have the right to opt out of biometric profiling without facing discrimination or undue burden. Organizations must provide alternative methods of identification or verification that do not rely on biometric data, ensuring individuals’ autonomy and freedom of choice.
- **Right to Explanation and Redress**: Individuals should have the right to an explanation when subjected to biometric profiling decisions, especially in denial of services, security actions, or other significant consequences. There should be mechanisms for individuals to contest and seek redress against incorrect or unfair biometric profiling outcomes.
- **Time-Bound Data Retention and Deletion**: Biometric data should not be stored indefinitely. Organizations must establish clear policies for data retention, ensuring that biometric data is deleted once it is no longer necessary for the original purpose. Individuals should have the right to request the deletion of their biometric data.

[12] It should be noted, however, that the systematic collection of data on all persons and ethnicities that have previously been mismatched cannot serve as a remedy in itself. Although greater demographic representativeness in training and test data may reduce error rates, comprehensive biometric data collection of this kind gives rise to other significant concerns — including intensified privacy and data protection risks, the expansion of surveillance infrastructure, and the potential for misuse — and may thus entrench the very power asymmetries that such systems are meant to address.

## 2.3 Industry & Critical infrastructure

Integrating artificial intelligence within industrial sectors such as transportation, agriculture, manufacturing, and civil infrastructure has marked a significant evolution in technological advancement and societal transformation. Historically, the industrial adoption of AI can be traced back to the late 20th century, coinciding with advancements in computational power and machine learning algorithms, among other rule-based automation methodologies [23, 92]. These early implementations primarily focused on automating repetitive tasks and optimizing operational efficiency. Over the decades, AI's capabilities have grown, leading to its pervasive presence across various industrial domains.

In contemporary society, AI has become deeply embedded within industrial processes, especially those related to Digital technologies and the digitization of informational interactions, smart manufacturing, scalable real-time decision-making, and, more recently, the automation of low-level clerical tasks and activities [58]. However, this use is embedded in other critical aspects of civil infrastructure and its tangential industries. For example, in transportation, AI-powered systems augment logistics through intelligent routing and autonomous vehicles [81]. The agricultural sector leverages AI for precision farming, utilizing data analytics and robotics to optimize crop yields and resource management [33]. Manufacturing has seen a paradigm shift with the introduction of AI-driven predictive maintenance, quality control, and supply chain optimization [70]. Moreover, several aspects of civil infrastructure, such as public transportation, traffic management, urban planning, waste collection, and other public service delivery, currently benefit from AI, as many cities strive to add the prefix "smart" to their list of descriptors [4].

Despite AI's numerous benefits to industrial sectors, it poses several significant risks that must be addressed to ensure responsible and ethical deployment. One primary concern is the potential for job displacement due to automation, where AI systems can replace low-level (clerical) tasks and even more complex roles, leading to significant socio-economic impacts [120, 117]. For instance, adopting autonomous vehicles in transportation could reduce the demand for drivers, thereby affecting employment in the transportation sector [25]. Additionally, reliance on AI for decision-making in critical infrastructure (e.g., water, gas, and energy supply) can lead to an overdependence on technology, where system failures or malfunctions could disrupt entire supply chains and production processes [105, 2, 107]. In short, while the integration of AI can significantly enhance the efficiency of certain aspects of modern life in a scalable manner, in areas where critical infrastructure becomes interconnected and interdependent on such systems, caution and oversight must be stressed to the fullest of our abilities.

The European Union has recognized and addressed these potential risks through the proposed EU AI Act. According to the Act, AI systems intended to be used as safety components in the management and operation of critical digital infrastructure, road traffic, or in the supply of water, gas, heating, or electricity (i.e., critical infrastructure) are classified as high-risk AI systems under Annex III. This classification underscores the importance of stringent regulatory measures to ensure these systems are designed, implemented, and monitored in ways that prioritize security to minimally acceptable standards. At the same time, the Act also mentions in certain sections the care and attention required when dealing with AI and how it affects workers and the workplace in general, like the need for employers to communicate when workers are subject to being targets of high-risk AI systems (Article 26), and other aspects related to the protection of workers and employment (Recital 9).[13]

In summary, the EU AI Act resonates with two main concerns within industrial work: the risks related to AI use in high-risk (i.e., critical infrastructure) applications and the effects of intelligent automation on workers' rights and the labor market.

### Incidents & Mishaps

- **Tesla Recalls 360,000 Vehicles**: A component of Tesla's Full Self-Driving (FSD) system has been deemed by regulators to increase crash risk by exceeding speed limits or navigating intersections unlawfully or unpredictably, prompting the recall of hundreds of thousands of vehicles. According to the National Highway Traffic Safety Administration, Tesla's FSD feature "led to an unreasonable risk to motor vehicle safety based on insufficient adherence to traffic safety laws", and it could violate traffic laws at some intersections *"before some drivers may intervene"*.
- **False Negatives for Water Quality**: The city of Toronto implemented an AI predictive modeling system to replace traditional methods for assessing beach water quality. However, a local water advocacy group found conflicting results using conventional testing methods. Despite the developer's claim that the tool achieved over 90% accuracy in predicting safe swimming conditions, it failed significantly. On many days when the water was unsafe, the AI tool incorrectly deemed the beaches safe.

[13] In Recital 48, the EU AI Act establishes "workers' rights" (e.g., International Labour Standards) as fundamental rights to be accounted for during the risk assessment of AI systems.

- **Scheduling Solver Degenerates Flight Network**: Southwest Airlines experienced severe disruptions when its crew scheduling software, SkySolver, failed to recover from weather-induced cancellations, leaving passengers stranded for days. The overwhelmed system forced manual sorting of crew assignments, leading to delays and massive cancellations. Over 13,000 flights were canceled, damaging Southwest’s reputation and drawing federal criticism. Executives acknowledged the need for modernization, recognizing that their unique operational model and outdated systems had made their network vulnerable.

### Involved Actors and (Potentially) Affected Persons

Below, we have a list of possible actors and affected persons specific to the context of the Industry and Critical Infrastructure (Table 2.3):

| **Stakeholder Type** | **Description** |
| --- | --- |
| **Transportation Companies** | Companies utilizing AI for intelligent routing, autonomous vehicles, and logistics optimization |
| **Agricultural Firms** | Companies leveraging AI for precision farming, data analytics, and robotics to enhance crop yields and resource management |
| **Manufacturing Enterprises** | Firms implementing AI-driven predictive maintenance, quality control, and supply chain optimization |
| **Civil Infrastructure Authorities** | Organizations managing AI applications in public transportation, traffic management, urban planning, and waste collection |
| **Regulatory Bodies** | Entities like the European Union, which create regulations (e.g., the EU AI Act) to ensure the safe and ethical deployment of AI in critical infrastructure |
| **Workers and Labor Unions** | Employees and organizations concerned with the impact of AI on job displacement, working conditions, and workers’ rights |
| **AI Technology Providers** | Companies developing AI solutions for various industrial applications, including automation and decision-making systems |
| **Public Service Providers** | Entities using AI to enhance public services, such as water, gas, heating, and electricity supply |
| **Research and Advocacy Groups** | Organizations assessing the impact of AI on industries and advocating for responsible and ethical AI use |

### Value Conflicts and Tensions

Integrating AI within industry and critical infrastructure domains represents a significant technological advancement, promising enhanced efficiency, productivity, and safety. However, this integration also brings forth complex value conflicts that require careful consideration to balance technological benefits with societal and ethical concerns. One of the primary value conflicts arises between the drive for efficiency and the need for accountability. Traditional and analogous forms of decision-making, although often slower and prone to human error, offer a level of transparency and traceability crucial for accountability. While AI algorithms, particularly those operating as "black boxes," can significantly increase efficiency by automating numerous decisions required for modern society to function, in high-stakes scenarios, the lack of interpretability in AI systems can obscure accountability, making it challenging to identify and rectify hidden flaws when these systems operate outside their training distributions [104].

Another critical conflict lies between automation’s benefits and human labor’s value. Even though AI can (could) automate tasks with high accuracy (and safety), it poses a significant threat to employment. The displacement of entire classes of workers, such as drivers, factory workers, and farmers, raises ethical questions about the justification of labor displacement in the pursuit of efficiency [37]. The rise of AI, robotics, and automation challenges most people’s traditional labor-salary-dependent mode of life, leading to socio-economic tensions and concerns about workers’ rights. A canonical example of this is the potential reduction in the need for drivers due to autonomous vehicles, which represent a significant displacement of a nontrivial portion of many countries’ workforce.

Furthermore, the push to eliminate human error from critical decision-making roles introduces a conflict with the need for human accountability. AI systems can reduce errors in critical infrastructure management, such as water, gas, and energy supply, thereby enhancing safety and reliability. However, removing the human element from decision-making also eliminates the inherent accountability that comes with human oversight. In scenarios where AI systems fail, the lack of human intervention can exacerbate the consequences, leading to severe disruptions and highlighting the fragility of over-reliance on AI [108].

## Ethical Requirements

- **Avoid Untraceable Decisions**: AI systems, especially those functioning as "black boxes," can obscure decision-making processes, making identifying and rectifying issues difficult. AI systems must be designed with transparency in mind, providing transparent, interpretable, and traceable decision-making processes. Regular audits and documentation should be mandatory to ensure accountability.
- **Human Oversight and Intervention**: While AI can reduce human error, removing human oversight from critical decision-making roles can exacerbate the consequences of system failures. Human oversight must be integrated into AI systems, ensuring humans can intervene and override AI decisions. AI systems used in critical infrastructure should not operate without a human-in-the-loop mechanism.
- **Worker Protection and Fair Transition**: Task automation by AI systems poses a significant threat to employment, potentially displacing entire classes of workers and raising ethical concerns about labor rights and socio-economic impacts. Policies must be implemented to protect workers, including retraining programs, fair transition plans, and social safety nets to support those affected by automation. Worker unions should be involved in discussions about AI deployment in the workplace.
- **Robustness and Reliability**: AI systems used in critical infrastructure must operate reliably to prevent disruptions that could have widespread and severe consequences. They must undergo rigorous testing and validation to handle real-world conditions and edge cases. Continuous monitoring and maintenance are essential to maintaining their reliability.
- **Sustainability and Environmental Responsibility**: The deployment of AI in industry can have environmental impacts, such as increased energy consumption and resource use. AI systems must be designed and implemented with sustainability in mind, minimizing their ecological footprint and promoting the responsible use of resources.

## 2.4 Law Enforcement

Law enforcement plays a pivotal role in maintaining stability in modern society. Broadly speaking, it involves activities aimed at preserving public safety and upholding social order. While the term is often used interchangeably with policing, law enforcement is only one component of the wider responsibilities police officers carry. Contemporary police forces (i.e., those tasked with enforcing the law) also engage in crime prevention, emergency response, community outreach, public education, and other forms of social maintenance. This breadth of duties makes it difficult to define policing and law enforcement solely in terms of their ultimate objective: *the enforcement of laws.*

A commonly used definition for law enforcement is the means-based definition of Egon Bittner's [19], where law enforcement practices can be characterized by *"their capacity to employ nonnegotiable coercive force in situations that demand immediate and decisive action"*. This definition highlights the unique authority of law enforcement authorities to use force and underscores the distinction between policing and other forms of social service or regulation. Meanwhile, according to the definitions adopted by the EU AI Act (Article 3), law enforcement is defined as:

> *[...] any public authority competent for the prevention, investigation, detection, or prosecution of criminal offenses or the execution of criminal penalties, including the safeguarding against and the prevention of threats to public security; or any other body or entity entrusted by Member State law to exercise public authority and public powers for the purposes of the prevention, investigation, detection, or prosecution of criminal offenses or the execution of criminal penalties, including the safeguarding against and the prevention of threats to public security.*

Given the significant authority vested in law enforcement agencies to use force, including the power to restrict individual liberties, concerns about the misuse or abuse of this power are paramount [67, 89]. The capacity to employ force places substantial responsibility on law enforcement authorities to act judiciously and ethically. Consequently, ensuring robust mechanisms for accountability and transparency is critical in maintaining the integrity of law enforcement practices. In sum, even without using AI, given the delicate nature surrounding law enforcement practices, their monitoring and scrutiny remain a constant topic of civil and public concern. Unsurprisingly, according to the EU AI Act (Annex III), bringing AI into this front is a practice categorized as high-risk.

Even so, artificial intelligence has increasingly become an integral tool in enhancing law enforcement practices [6, 100]. For example, in many places, Facial Recognition Technology (FRT) is one of law enforcement's most prominent AI applications, aiding in identifying individuals by analyzing facial features in images and video footage. This capability is crucial in managing vast amounts of video and image data, reducing fatigue and human error, and thus improving the efficiency of policing and law enforcement practices [48]. Many other use cases could be cited, like the use of AI in video analytics to detect and respond to traffic accidents in real-time [29], the employment of AI algorithms in certain types of forensic processes (e.g., DNA analysis) [38], monitoring and flagging of fraudulent financial transactions [13], predictive policing and crime forecasting [10], or the use of robotics to perform tasks such as surveillance, search and rescue operations, and even provide real-time situational awareness [90].

Practices related to law enforcement are extensively mentioned in the EU AI Act. Besides the already general practice of law enforcement being categorized as high-risk according to Annex III of the Act, we have explicit mentions of practices like predictive policing (e.g., assessing the risk of a person offending or re-offending based on a personality or past criminal behavior analysis), biometric-based classification (e.g., using FRT to determine a person's identity), emotion or lie detection (e.g., AI-assisted polygraphs or similar tools), and criminal profiling (e.g., profiling of natural persons in the course of a criminal investigation), being categorized as high risk.

Some of the practices mentioned above can be found in Article 5, under the *"Prohibited AI Practices"* section of the Act. For example, real-time remote biometric identification and predictive systems to forecast the risk of criminal behavior are forbidden. However, under specific contexts, such as preventing imminent threats to life, safety, or terrorist attacks, which are part of law enforcement practices, such AI usage is demoted to a high-risk application and requires the most stringent forms of standardization and regulation. In short, several sections of the EU AI Act emphasize strict limitations (e.g., Articles 14 and 26, and Recitals 33, 34, 38, 59, and 94), safeguards, and the need for judicial oversight to ensure that these tools are used in a manner consistent with protecting fundamental rights when used for such delicate ends.[14]

[14] It is important to note that this Regulation does not, in specific cases, apply to AI systems developed for military usage or national security purposes, regardless of the entity involved, as these areas are governed by public international law and national regulations. However, suppose such AI systems are repurposed for civilian, law enforcement, or public security purposes. In that case, they must comply with this Regulation. When an AI system is used for excluded (military, defense, or national security) and non-excluded (civilian or law enforcement) purposes, it must adhere to the Regulation for the non-excluded use, while the exclusion remains valid for its military or national security applications (Recital 24).

### Incidents & Mishaps

- **Malfunctioning Automated License Plate Reader**: An automated license plate reader (ALPR) in a Kansas City suburb misread a "7" as a "2", leading police to mistakenly believe that lawyer Mark Molner's BMW was a stolen Oldsmobile. While driving home from his wife's sonogram, Molner was pulled over by officers, one of whom had his gun unholstered, although not pointed at him. The officers informed Molner that the license plate error triggered the stop. After confirming the mistake, they allowed him to leave.
- **FRT-based Wrongful Arrest**: In January 2020, Robert Julian-Borchak Williams, a Black man, was wrongfully arrested by Detroit police due to a faulty facial recognition match that linked him to a shoplifting incident dating back two years. Despite having no involvement in the crime, Williams was handcuffed in front of his family, fingerprinted, and detained overnight. The charges were later dropped, but the incident highlights the flaws and biases in facial recognition technology, particularly its tendency to misidentify people of color.
- **ShotSpotter Algorithm Causes Wrongful Imprisonment**: Michael Williams, 65, was wrongfully jailed for nearly a year, accused of killing a man during a night of unrest in Chicago in 2020. The key evidence against him came from ShotSpotter, a surveillance technology that uses acoustic sensors and algorithms to detect gunshots. The case was dismissed after prosecutors found insufficient evidence. Courts are increasingly scrutinizing ShotSpotter's evidence, with some judges ruling it inadmissible due to its lack of peer-reviewed validation.

### Involved Actors and (Potentially) Affected Persons

Below, we have a list of possible actors and affected persons specific to the context of Law Enforcement (Table 2.4):

| Stakeholder Type | Description |
| --- | --- |
| **Law Enforcement Agencies** | Public authorities tasked with enforcing laws, maintaining public order, and ensuring public safety |
| **AI System Providers** | Companies or organizations that develop, manufacture, or distribute AI systems for law enforcement purposes |
| **End-Users (Deployers)** | These are law enforcement officers and personnel who directly use AI systems in their daily operations, such as detectives, forensic analysts, or patrol officers |
| **Judiciary and Legal Authorities** | Courts, judges, lawyers, and legal oversight bodies are responsible for ensuring that AI usage in law enforcement complies with legal standards |
| **Citizens and Affected Persons** | Individuals who may be directly or indirectly impacted by AI use in law enforcement. This includes suspects, victims, and the broader public whose data is processed by AI systems, such as facial recognition or predictive algorithms |

### Value Conflicts and Tensions

The integration of AI into law enforcement creates a delicate balance between improving public safety and protecting fundamental rights. Technologies such as facial recognition and predictive policing promise to enhance the efficiency of police work, enabling faster and more accurate responses to crime. These tools can automate a range of tasks, from analyzing video footage to monitoring traffic patterns and identifying potential crime hotspots, allowing officers to allocate resources more strategically. Yet such gains in efficiency often carry significant privacy risks. AI systems, particularly those using facial recognition, depend on the large-scale collection and analysis of personal data, including images of individuals' faces, which may be gathered and processed without their knowledge or explicit consent [21, 35].

In addition to privacy issues, the reliance on AI in law enforcement introduces challenges related to accountability. While automation can streamline processes, it is more difficult to pinpoint responsibility when systems malfunction or produce erroneous results, such as wrongful arrests [51]. The opacity of AI decision-making can obscure who is accountable for these mistakes – whether the developers, the law enforcement officers using the technology, or other stakeholders.

Another pressing concern is the potential for AI tools to deepen existing social biases. Although often regarded as objective and impartial, AI systems developed through machine learning inherit the limitations of the data on which they are trained [98]. In practice, facial recognition and predictive policing algorithms have been shown to misidentify people of color and other marginalized groups at disproportionately high rates, thereby perpetuating racial and gender biases in the criminal justice system [97, 3]. The notion that AI systems are inherently less biased than humans has been repeatedly challenged, with evidence indicating that these technologies can even amplify discriminatory practices [94]. Moreover, unlike humans, AI systems cannot readily self-correct without substantial modifications to their underlying architecture, making the persistence of bias particularly difficult to address.

Transparency is essential for sustaining public trust and ensuring accountability in the use of AI within law enforcement. Clear communication about how these systems are deployed and how they function is key to guaranteeing that their application remains fair and subject to public scrutiny. Yet achieving transparency is far from straightforward, particularly when AI is used in contexts tied to national security or covert operations, where a degree of secrecy is unavoidable. This tension, underscores the persistent challenge of balancing public oversight with the protection of sensitive information.

As law enforcement becomes increasingly automated, another concern emerges: the erosion of human judgment in critical decision-making. While AI can improve operational efficiency by detecting suspicious activity or forecasting potential crimes, it cannot replicate the empathy, moral reasoning, and discretion that human officers bring to their roles. Fully automated systems, operating without meaningful human oversight, risk stripping law enforcement of its human dimension and reducing its ability to make nuanced decisions, particularly in situations that demand compassion or ethical sensitivity [50].

## Ethical Requirements

- **Transparent Automation in Law Enforcement**: AI systems used in law enforcement must operate transparently. This includes law enforcement agencies clearly explaining how these systems function, disclosing when and how AI technologies are being used, and describing the data they process. This transparency is essential for public trust and accountability.
- **Human Accountability and Oversight**: Given the significant consequences wrong decisions can have in law enforcement, accountability mechanisms must be established. These should clearly define who is responsible for AI-related errors, including wrongful arrests or misidentifications, whether the developers, system providers, or law enforcement officers. Finally, human officers should always remain the ultimate decision-makers, especially in sensitive contexts such as arrests, sentencing, or use of force.
- **Bias Mitigation and Fairness**: AI systems should be designed and trained to mitigate bias, particularly racial, gender, socioeconomic biases, and all other forms of prejudice rooted in sensitive/protected personal attributes. Hence, providers must ensure that the data used for training AI models is representative and free from discriminatory patterns. At the same time, deployers must be aware of the inherent limitations and tendencies of the technology being used.
- **Privacy and Data Protection**: The mass collection of personal data, mainly through facial recognition and other biometric technologies, necessitates stringent privacy protection. AI systems must be developed with privacy-preserving mechanisms like anonymization and encryption. Law enforcement agencies should also ensure that individuals’ data is only collected and processed when legally justified and with respect for the consent of the data subject in question.
- **Proportionality and Necessity**: The deployment of AI in law enforcement should follow the principles of proportionality and necessity, meaning that AI should only be used when it is the most appropriate tool for the task and when the benefits of its use clearly outweigh the risks. High-risk AI applications, such as those related to biometric identification or predictive policing, should be restricted to situations with significant and justifiable threats to public safety and should always be subject to scrutinous review.

## 2.5 Medicine & Care

The use of AI and its involvement in medicine and other care-related fields can be traced to the dawn of computer science and AI research. In the 1940s and 1950s, as computers and artificial intelligence emerged, the medical field quickly recognized their potential [60]. In 1959, Keeve Brodman and colleagues hypothesized that, eventually, machines would be able to interpret symptoms for accurate diagnoses logically [22], while by 1970, William B. Schwartz predicted that by 2000, computers would significantly enhance or even replace some intellectual functions of physicians [110]. However, by the late 1970s, the main approaches (i.e., rule-based systems and pattern recognition) failed to meet expectations, and despite advancements, by the 1980s, AI and computational diagnostics were still far from bringing the anticipated revolution foreshadowed in the 50s [111].

Nonetheless, in the 1990s and early 2000s, significant progress was made in automating repetitive medical tasks prone to human error. For example, advancements in computer reading of electrocardiograms, white-cell differential counts, and the analysis of retinal photographs and skin lesions were all made more efficient via the use of machine-assisted diagnosis [20, 15, 26]. These machine-aided tasks have mainly been accepted and integrated into everyday medical practice. However, they still require skilled oversight and are not flawless. Since then, AI (especially machine learning) has expanded beyond image analysis in medicine. These technologies now help identify infectious disease outbreaks [101], combine clinical and genetic data to detect rare and common conditions [31], discover new drugs [30], and support hospital business operations [52].

Nowadays, AI’s influence has extended beyond medicine, reaching various fields related to healthcare, such as nursing, sports, and psychology. For example, in nursing, AI-driven systems assist in patient monitoring, ensuring timely medication administration, and identifying potential health risks before they become critical [102]. In the field of sports medicine, AI is used to assess athletic performance, anticipate injury risks, and design individualized training and rehabilitation programs [131, 87]. Meanwhile, AI tools are utilized in psychology for mental health assessments and therapy, such as chatbots that enhance cognitive behavioral therapy exercises, making mental health services more accessible and reducing the stigma associated with seeking help [88].

Just as the field of medicine has a deeply intertwined history with the development of AI, the same can be said of medicine and ethics, especially in its applied form [62]. Hence, when establishing requirements for AI use in healthcare settings, it is essential to acknowledge the ethical principles and values underlying the practice of care-related activities. Key among these values is *beneficience*, which mandates healthcare providers and caretakers to act in the best interest of patients by promoting their well-being. *Non-maleficence* complements this by emphasizing the importance of avoiding harm and minimizing suffering. *Autonomy* is another cornerstone, underscoring the need to respect patients’ rights to make informed decisions about their care, supporting the idea that patients should be free to choose or refuse treatments based on their values and preferences. Lastly, *justice* in medical ethics demands fairness and equity in distributing healthcare resources and treating all individuals, ensuring that no one is discriminated against based on race, gender, socioeconomic status, or other factors. These principles have historically guided care-related practices and serve as a source of normative guidance when navigating the realm of AI innovation in healthcare [16, 41].

Hence, many aspects of AI-powered diagnosis and care systems must somehow accommodate these principles, be that by ensuring the protection of patient data and compliance with privacy laws, preventing the use of systems that might discriminate against minorities, tracing causal explanations for machine-generated diagnostics, establishing clear protocols for determining responsibility and rectifying mistakes, and at last, always safeguarding patient and care worker autonomy [7, 43]. In terms of data protection, the GDPR significantly shapes how AI can be used in medical and care settings within the European Union, establishing minimal safety requirements like implementing data minimization techniques, anonymizing datasets where possible, and providing clear information about data usage to patients [115, 66].[15]

Meanwhile, when it comes to the EU AI Act, all types of AI-assisted applications used by public authorities or on their behalf, such as those evaluating eligibility for healthcare services, risk assessment and pricing for life and health insurance, and systems for emergency call classification and patient triage, are classified as high-risk (Annex III). At the same time, according to Recital 96, in applications involving medicine and care, the Act mandates a fundamental rights impact assessment before deployment and whenever relevant factors change regarding the AI application, to ensure such technologies are not high-risk, i.e., they pose significant risk of harm to the health, safety or fundamental rights of natural persons (Articles 6 and 7).

[15] A brief overview about how EU legislation deals with the challenges of AI in healthcare besides the AI Act can be found here. Part of it is the European Health Data Space Regulation (EHDS). Moreover, the Product Liability Directive (PLD) has been updated.

### Incidents & Mishaps

- **AI algorithm denies health coverage**: UnitedHealthcare, an American multinational health insurance and services company, allegedly used a faulty AI algorithm (with a 90% error rate), culminating in unlawful health coverage denials to their clients. This event culminated in a class action suit, in which the complaint alleged that "the elderly are prematurely kicked out of care facilities nationwide or forced to deplete family savings to continue receiving necessary care, all because an AI model ’disagrees’ with their real-life doctors’ recommendations."
- **Chatbot gives unauthorized diet advice to users suffering from eating disorders**: The National Eating Disorders Association, an American non-profit organization devoted to preventing eating disorders, has shut down its chatbot named Tessa after it gave weight-loss advice to users seeking help for eating disorders. More specifically, Tessa encouraged intentional weight loss, recommending users lose 1-2 pounds weekly and work towards a daily 500-1000 calorie deficit.
- **Stanford vaccine algorithm unfavored front-line doctors**: During the first years of the COVID-19 pandemic, Stanford Medical Center’s distribution algorithm only designated 7 of 5,000 vaccines to front-line workers regularly exposed to COVID-19. The confidence attributed to this planning algorithm led to a distribution plan that severely overlooked some of the most vulnerable people during the COVID-19 pandemic.

### Involved Actors and (Potentially) Affected Persons

Below, we have a list of possible actors and affected persons specific to the context of Medicine and Care (Table 2.5):

| Stakeholder Type | Description |
| --- | --- |
| **AI Development Companies** | Companies that create AI algorithms for healthcare, such as those developing AI for medical imaging, diagnosis, or treatment recommendations |
| **Health Insurance Companies** | Companies developing and using AI to determine coverage and claim approvals |
| **Hospitals and Clinics** | Organizations utilizing AI systems for patient management, diagnosis, and treatment planning |
| **Health Organizations** | Care-related organizations using AI tools for patient engagement and support |
| **Medical Device Companies** | Manufacturers of AI-powered diagnostic tools and systems in the EU |
| **Medical Supply Distributors** | Suppliers of AI-driven healthcare tools and software within the EU |
| **Patients** | All those receiving diagnoses, treatment, or advice from AI systems |
| **Next to kin of patients** | Oftentimes experience heightened distress due to uncertainty, loss of control, communication gaps and caregiving, all of which can be influenced if AI systems are involved in diagnosis and treatment |
| **Healthcare Workers** | All health workers whose workflow and decisions are impacted by AI systems |

### Value Conflicts and Tensions

Integrating artificial intelligence in medicine and care-related fields presents numerous opportunities for enhancing healthcare services. However, it also introduces a complex landscape of value conflicts that need careful consideration to ensure ethical deployment.

For starters, medical diagnostics and care-related technologies demand high-quality, accurate data to function effectively. However, achieving this accuracy in the EU involves navigating the constraints of privacy laws (i.e., GDPR). While it is possible to develop state-of-the-art AI systems that respect privacy concerns, it can introduce complications and additional costs [76, 18]. While the European Union’s AI Act, specifically Recital 58, emphasizes the need for non-discriminatory access to health data while preserving privacy, security, and transparency, this raises practical challenges in balancing the need for high-quality data to train AI systems with the imperative to protect individual privacy. Data-driven technologies in healthcare usually require vast amounts of personal and sensitive information to function effectively, particularly for accurately modeling rare events and inputs [129].

Meanwhile, beneficence in healthcare emphasizes promoting patient well-being, which can be significantly enhanced through AI-driven automation, particularly in resource-limited settings [86]. Automation can extend healthcare services to regions lacking sufficient human care providers. However, this may clash with the value of human autonomy. At the same time, over-reliance on automated systems may undermine human decision-making [49], especially when patients are subject to processes incapable (or insensitive) of accommodating individual preferences and needs.

Finally, developing and deploying AI systems in healthcare, such as language models, chatbots, and image classifiers, requires substantial resources [71]. The pursuit of beneficence, which involves improving current lives through advanced healthcare technologies, often conflicts with sustainability goals aimed at conserving resources for future generations. Striking a balance between using resources to enhance present healthcare and ensuring sustainable practices is a critical value conflict in the ongoing development of not only AI in medicine, but all tangential fields that benefit from the development and use of large-scale AI systems.

## Ethical Requirements

- **Privacy and Data Protection**: Actors using AI systems in medicine and care-related domains must implement robust data protection measures, including data minimization, encryption, anonymization, and clear patient consent protocols. The use of AI in healthcare requires significant amounts of sensitive personal data, which must be protected to maintain patient confidentiality and comply with regulations such as GDPR.
- **Minimizing Harm and Protecting Fundamental Rights**: AI systems must be designed and deployed to avoid harming patients. This includes implementing stringent safety protocols and continuous monitoring to detect and prevent adverse effects. Additionally, AI applications must ensure that fundamental rights are respected and protected. Ensuring patient safety and minimizing harm are paramount, alongside protecting fundamental rights to uphold the integrity of healthcare services.
- **Glass Models over Uninterpretable Models**: Transparent and explainable algorithms should be prioritized over black box models in healthcare applications. Patients and healthcare providers must understand how AI systems make decisions to trust and effectively use these technologies.
- **Fair Treatment and Access to Healthcare**: AI systems developed via a learning paradigm should use diverse and representative training data, employ fairness-aware algorithms, and conduct regular bias audits to ensure equitable treatment of all patients. Just like the practices of medical ethics, AI ethics in medical and care-related contexts should prioritize questions of non-discrimination, avoiding unfair discrimination in medical treatment and access to it.
- **Preserve Patient Autonomy**: AI use in medicine and care-related applications must ensure that patients are fully informed about its potential risks and benefits. People affected by automated decisions should also have the right to opt out or request a human to oversee said decision. Respect for human autonomy is a fundamental ethical principle in healthcare.

## 2.6 Social Media

Social media, a term now ubiquitous in contemporary discourse, has profoundly evolved since its inception in the late 20th and early 21st centuries [116]. Initially emerging as platforms designed for simple digital interactions and community building, such as Six Degrees and Friendster, social media has transformed into a complex ecosystem encompassing various forms of communication, entertainment, and commerce. Platforms like LinkedIn, Facebook, Twitter, Instagram, and TikTok are currently some of the leading virtual media we use to communicate with each other, share information, and engage with content, embedding themselves deeply into the fabric of daily life and societal functions.

In contemporary society, social media functions as far more than a tool for casual interaction; it has become an almost unavoidable medium for information exchange, political mobilization, and cultural connectivity. On the positive side, the rapid circulation of news and ideas across networks can shape public opinion and influence political outcomes, as seen in the Arab Spring [122] and the global spread of the #MeToo movement [80]. For businesses, social platforms are now indispensable, facilitating targeted marketing, direct customer engagement, and brand development [36]. In short, integration of social media into daily life is so pervasive that it not only influences mental health and social dynamics but also reshapes community structures [5]. Yet, this ubiquity comes with significant challenges, including the spread of misinformation, growing concerns over privacy, and the ethical dilemmas of algorithm-driven content curation.

For example, it is well known that the extensive integration of social media into modern life has paradoxically led to increased feelings of loneliness and social isolation. Despite the promise of enhanced connectivity, platforms like Facebook and Instagram often exacerbate feelings of inadequacy and disconnection among users [9]. Moreover, the influence of digital media on the younger generation is profound, impacting their cognitive and social development in ways that are yet to be fully understood [113]. Further complicating the landscape, the ethical practices of social media companies have, for quite some time, come under intense scrutiny. For example, authors like Jaron Lanier have articulated that current social media platforms engage in ethically dubious behaviors, such as data selling and user manipulation, often prioritizing profit over societal or individual well-being [72]. These practices raise questions concerning the ethical use of personal data, the value of human autonomy, and the practices tied to the idea of surveillance capitalism, where corporations, governments, and other entities exploit and monetize user privacy.

The EU AI Act, though not explicitly focused on social media applications, indirectly addresses several issues highly relevant to such platforms. A central concern is the use of AI for social scoring. As outlined in Recital 31, social scoring by public or private actors can result in discriminatory treatment, social exclusion, and violations of fundamental rights, including dignity, equality, non-discrimination, and justice. To mitigate these risks, the Act prohibits AI systems that employ such scoring practices when they produce detrimental or unfavorable consequences.[16]

The Act also highlights the considerable influence of AI-driven recommendation systems in shaping human behavior on social media. Recital 29 warns that such systems can significantly distort human decision-making, undermining individual autonomy. Accordingly, the Act stipulates that AI systems likely to have seriously harmful effects on users’ physical or psychological well-being, or their financial interests, should be classified as high-risk and subject to prohibition. Summarizing, the EU AI Act resonates with two main concerns within social media: the potential for AI-powered social media to host AI systems that score individuals in detrimental ways and the influence AI systems can have on human behavior.

### Incidents & Mishaps

- **A Korean interactive Facebook chatbot engages in derogatory and discriminatory speech**: Lee Luda, a chatbot designed to emulate a 20-year-old Korean university student, produced homophobic slurs and derogatory remarks about lesbians, Black people, and individuals with disabilities. Deployed on social media without adequate safeguards, such poorly developed AI systems can exacerbate the spread of toxic content and contribute to heightened polarization on these platforms [59].
- **Deepfakes and bots shaping political discourse**: In Turkey, President Recep Tayyip Erdoğan’s main political opponent accused Russia of deploying deepfakes and other AI-generated content to interfere in the country’s presidential election. Similarly, researchers discovered that nearly half of the Twitter accounts advocating to "reopen America" during the COVID-19 pandemic were automated bots. The unchecked use of AI-generated content on social media thus enables certain actors to amplify political agendas and manipulate public opinion [64].

[16] Ambiguity nevertheless persists regarding the scope of "social scoring" under the Act. For example, platforms with social features, such as Uber’s public driver ratings [103], may fall within its ambit. Social media platforms, in particular, appear especially vulnerable to practices that could be interpreted as prohibited social scoring.

- **LinkedIn's search algorithm exhibits gender bias**: Until September 7, LinkedIn's search function produced irregular results when users looked for female names. For example, a query for "Stephanie Williams" returned the suggestion "Stephen Williams", despite more than 2,500 users actually named Stephanie Williams. Such flawed algorithmic design, when embedded in professional networking platforms, risks reinforcing gender inequality in the workplace by distorting access to opportunities and connections [79].

### Involved Actors and (Potentially) Affected Persons

Below, we have a list of possible actors and affected persons specific to the context of Social Media (Table 2.6):

| Stakeholder Type | Description |
| --- | --- |
| **Social Media Companies** | Facebook (Meta), Twitter, LinkedIn (Microsoft), TikTok, Instagram, among others |
| **AI Content Creation Companies** | Companies developing AI tools for content generation, such as Copy.ai, and Jasper |
| **Political Campaigns Teams** | Campaign teams using AI for targeted ads and content generation |
| **Marketing Agencies** | Agencies using AI tools for managing social media campaigns under their own brand |
| **Corporate Social Media Teams** | In-house teams managing AI-driven social media activities for corporations |
| **Media Organizations** | News outlets using AI to distribute content on social media |
| **App Stores** | Google Play, Apple App Store, distributing AI-powered social media apps |
| **Social Media Users** | Individuals or entities using AI-powered features on social media platforms |
| **Content Creators** | Influencers and creators affected by AI algorithm biases or content distribution issues |

### Value Conflicts and Tensions

Privacy protection frequently stands in tension with the operational demands of social media platforms, particularly those that rely on AI-driven systems such as recommendation engines and search algorithms. These systems depend on large-scale data collection to deliver personalized experiences that maximize user engagement. For example, recommendation engines draw on users' past behaviors, preferences, and interactions to suggest content, connections, or targeted advertisements [77]. Likewise, search engines on social media platforms employ user data to tailor and refine search results, ensuring that relevant information is surfaced efficiently [74].

This pervasive reliance on personal data, however, raises significant privacy concerns. Users are often unaware of the scope of data collection or the full implications of its use, creating risks of misuse or unauthorized disclosure of sensitive information [93]. Regulatory frameworks such as the GDPR seek to mitigate these risks by imposing strict consent and data protection requirements, thereby reinforcing user privacy. Yet, these safeguards also present challenges for platform functionality: restricting data access can diminish the accuracy of algorithms, resulting in less precise recommendations and search outcomes, which may in turn reduce user satisfaction [11].

Striking an appropriate balance between privacy protection and system robustness is therefore a delicate and ongoing challenge. Platforms must comply with legal obligations and build user trust through data safeguards, while simultaneously preserving the quality and reliability of AI-driven services. This tension mirrors similar dilemmas in the domain of fairness. For instance, while being "seen" might be regarded as a privacy violation, being "mis-seen" (or misjudged) constitutes a failure of fair treatment. Addressing fairness becomes even more complex when the data necessary to evaluate or mitigate bias involves sensitive attributes that warrant protection [125]. Moreover, within machine learning paradigms, insufficient representation of rare or intersectional features compounds the challenge, i.e., expecting algorithms to learn meaningful patterns from long-tailed distributions often exceeds their practical capabilities.

## Ethical Requirements

- **Privacy and Data Protection**: The vast amounts of personal data collected by social media platforms for AI-driven services can lead to privacy violations if not adequately protected. Hence, social media platforms must implement robust privacy measures, including data encryption, anonymization, and stringent access controls, to safeguard user data.
- **Clear and Understandable AI use**: Users need to understand how their data is used and how AI-driven decisions are made to build trust and ensure fairness. Platforms must provide clear and accessible information about data collection practices, AI algorithms, and their decision-making processes. Regular audits and accountability mechanisms should be in place to address misuse and errors.
- **Avoid Unfair Discrimination**: AI systems can perpetuate and amplify existing biases, leading to unfair treatment of certain groups. Social media companies must actively identify and mitigate biases in their AI systems. This includes diversifying training data, employing fairness-aware algorithms, and conducting regular bias audits.
- **Respect to User Autonomy**: AI-driven recommendation systems and content curation can significantly influence user behavior and opinions, potentially undermining autonomy. Platforms should give users control over the algorithms that affect their experience, such as options to customize recommendations and transparency in content creation.
- **Avoid Misinformation and Disinformation Spread**: The rapid spread of misinformation on social media can have severe societal impacts, including influencing political outcomes and public health. Platforms must implement robust measures to detect, flag, and reduce the spread of misinformation, employing AI alongside human moderation to ensure the accuracy and reliability of information.

# 3 Closing Remarks

This catalog has sought to translate general ethical principles for trustworthy AI into concrete, field-specific requirements that reflect the varied operational, legal, and moral landscapes in which AI is deployed. As the EU AI Act and related policy instruments begin to shape certification practice, we would like to highlight three core takeaways from the research we performed in the writing of this document: (1) ethical requirements **must be contextualized** to the domain; (2) certification must be **iterative and evidence-based**; and (3), multi-stakeholder **participation is indispensable** to robust governance.

Context matters. While many principles and general ideas form the ethics domain, e.g., transparency, robustness, fairness, privacy, and human oversight, are broadly applicable, their operationalization differs substantially between domains. A one-size-fits-all checklist risks either being too vague to guide practice or too rigid to accommodate legitimate trade-offs. Certification frameworks, therefore, should encode domain-sensitive criteria and evaluation procedures that make explicit the trade-offs that were considered and the rationales behind them.

Certification must be iterative and empirically grounded. Given the rapid technical evolution of AI, standards and conformity-assessment procedures should be treated as living artifacts. Regular post-deployment monitoring, incident reporting, and real-world validation studies are essential to detect emergent harms, distributional shifts, and unintended side effects. In practice, this implies a lifecycle approach to certification that combines pre-deployment conformance checks with ongoing surveillance, periodic re-certification, and accessible mechanisms for redress.

Meaningful governance requires plural participation. Technical fixes alone cannot resolve many ethical tensions; lawmakers, domain experts, affected communities, workers’ representatives, civil-society organizations, and independent auditors must be involved in both the design of requirements and their assessment. This participatory approach helps surface contextual harms, align incentives, and foster public legitimacy for certification regimes.

To operationalize these higher-level prescriptions, we recommend the following priorities for future work on the certification of field-specific AI systems (please check our Catalog of General Ethical Requirements for AI Certification for a deeper dive into these types of requirements):

- **Develop domain-specific normative testbeds.** Create representative scenario-based evaluations for each field so that conformance tests capture realistic failure modes.
- **Promote transparency and documentation standards.** Standardize technical documentation (e.g., model cards, data sheets, and risk registers) and require traceable records that support audits and incident investigations.
- **Institutionalize continuous monitoring.** Define minimum monitoring obligations, reporting formats, and threshold-triggered reassessment procedures for certified systems in use.
- **Integrate socio-technical assessments.** Pair quantitative audits with qualitative, participatory reviews that capture things like distributional impacts and cultural sensitivities.
- **Foster interoperability between regulators and notified bodies.** Encourage shared protocols and tool-chains that allow technical committees, notified bodies, and practitioners to coordinate assessment methodologies and evidence requirements.

Certification should be seen not as a one-off regulatory hurdle but as an enabler of trust: an instrument that, if well designed, can align incentives, uncover risks early, and provide the public with reasoned confidence in AI systems. Achieving this vision requires persistent attention to context, a commitment to empirical validation, and inclusive governance practices. Finally, we hope this catalog helps move the debate from abstract principles to workable procedures that stakeholders can adapt and apply in the diverse fields considered in this study.